\documentclass[a4paper,11pt]{article}
\usepackage{jheppub}
\usepackage{amsmath,amssymb,mathtools}
\usepackage{booktabs}
\usepackage{graphicx}
\usepackage{placeins}
\usepackage{float}
\usepackage{xcolor}
\usepackage{slashed}
\hypersetup{hypertexnames=false}

\allowdisplaybreaks[2]

\title{\boldmath Complete angular analysis of polarized top-quark decay at NNLO in QCD 
}

\author[a]{Long Chen,}
\author[a]{Zong-Guo Si}
\author[a]{and Guofu Xu}
\emailAdd{longchen@sdu.edu.cn}
\emailAdd{zgsi@sdu.edu.cn}
\emailAdd{gfxu@mail.sdu.edu.cn}
\affiliation[a]{School of Physics, Shandong University, Jinan, Shandong 250100, China}

\abstract{
 We present the next-to-next-to-leading-order (NNLO) perturbative QCD corrections to the angular distributions in the polarized top-quark decay $t(\uparrow)\to W^+ + X_b$, keeping a finite bottom-quark mass. For an on-shell $W$ boson, these angular distributions are determined by the complete set of eight helicity (polarization) structure functions that comprise three spin-independent and five spin-dependent functions and are obtained both in the massless-bottom approximation and with the bottom-quark mass retained. The results extend the existing next-to-leading-order predictions for these functions to NNLO and cover the $W$-boson helicity fractions, polar-angle asymmetries, and azimuthal correlations. The NNLO QCD corrections affect the helicity structure functions differently, thereby modifying the polar-angle and azimuthal correlations in the normalized decay distributions. We find that through NNLO the finite-bottom-mass effects modify the total width only at the per-mille level but are enhanced in relative terms in selected helicity-suppressed contributions.
}


\begin{document}
\maketitle
\flushbottom

\section{Introduction}
\label{sec:introduction}
The top quark is the heaviest elementary particle in the Standard Model (SM). It decays before hadronization, so information about its production spin state is retained in the angular distributions of its decay products~\cite{Bigi:1986jk}. Angular distributions in polarized top-quark decays therefore provide a sensitive probe of the chiral structure of the weak interaction of the top quark (i.e., the $Wtb$ vertex). In the SM, the top quark decays almost exclusively through $t\to b+W^+$, and the subsequent leptonic decay of the $W$ boson provides access to this spin information through charged-lepton angular distributions.

Polarized top quarks occur naturally in electroweak single-top production. In particular, the dominant $t$-channel single-top process at the LHC produces top quarks with a high degree of polarization along the spectator jet direction, which provides a natural spin quantization axis~\cite{Mahlon:1999gz,Espriu:2002wx}. 
Angular measurements in this channel have been used to constrain the $Wtb$ vertex and determine the top-quark polarization through multidimensional angular distributions and angular asymmetries~\cite{ATLAS:2017rcx,ATLAS:2017ygi,ATLAS:2022polarization}. 
CMS has also measured the polarization-angle distribution in $t$-channel single-top production at $\sqrt{s}=13$~TeV~\cite{CMS:2019jjp}. 
More recently, ATLAS has used a Fourier-based analysis of quadruple-differential angular decay rates at $\sqrt{s}=13$~TeV to constrain effective interactions in single-top production and decay~\cite{ATLAS:2025adk}.
In the narrow-width approximation for the top quark, production and decay can be combined while retaining their spin correlations; see, e.g., refs.~\cite{Bernreuther:2001rq,Bernreuther:2004jv,Campbell:2012uf,Bernreuther:2024ltu}.
NNLO calculations including QCD corrections to both production and decay, with spin correlations retained, are available for $t$-channel single-top production within on-shell factorized treatments~\cite{Berger:2016oht,Berger:2017zof,Campbell:2020fhf} and for top-quark-pair production~\cite{Behring:2019iiv,Czakon:2020qbd}. 
In these calculations, the NNLO decay corrections are evaluated in the massless-bottom approximation.

Consider the polarized top-quark decay $t(\uparrow)\to W^+ + X_b$ --- followed by $W^+\to\ell^+\nu_\ell$ --- the focus of the present work. 
Its three-angle distribution is described by three spin-independent and five spin-dependent helicity (polarization) structure functions. The inclusive width and conventional $W$-boson helicity fractions depend only on the spin-independent functions. Measurements of these helicity fractions include the ATLAS--CMS combination at $\sqrt{s}=8$~TeV and the ATLAS dilepton measurement at $\sqrt{s}=13$~TeV~\cite{CMS:2020ezf,ATLAS:2022rms}. The five spin-dependent structure functions describe the top-spin dependence of the individual $W$-helicity contributions and the interference between longitudinal and transverse $W$ states. 
The additional polarization and interference information accessible through top-quark decay angular distributions has been explored in refs.~\cite{Aguilar-Saavedra:2010ljg,Aguilar-Saavedra:2017wpl}.
The next-to-leading-order (NLO) QCD calculation of the six structure functions governing the polar-angle distribution for $m_b=0$~\cite{Fischer:1998gsa} was subsequently extended to all eight structure functions with exact bottom-quark-mass dependence~\cite{Fischer:2001gp}. 
At NNLO, the inclusive decay width~\cite{Blokland:2004ye,Chen:2022wit} and fully differential decay distributions~\cite{Gao:2012ja,Brucherseifer:2013iv} were calculated in the massless-bottom approximation. 
NLO QCD corrections to top-quark decay with an additional jet were calculated in refs.~\cite{Melnikov:2011qx,Bernreuther:2014dla}. 
The two-loop QCD helicity amplitudes for $t(\uparrow)\to b g\,\ell^+\nu_\ell$ were recently determined in ref.~\cite{Brancaccio:2026bdz}. 
The NNLO QCD corrections to the $W$-boson helicity fractions in unpolarized top-quark decay were calculated for a massless bottom quark in ref.~\cite{Czarnecki:2010gb}, where finite-bottom-mass and electroweak contributions were included separately at lower orders. 
For polarized top-quark decay, the NNLO QCD correction to the spin-analyzing power associated with the $W$-boson momentum direction was obtained in the massless-bottom approximation in ref.~\cite{Czarnecki:2018vwh}. 
Partial NNLO results for polarized structure functions, together with the corresponding positivity bounds, were discussed in ref.~\cite{Groote:2018a}.
Predictions for the inclusive width, $W$-boson helicity fractions, and semi-inclusive energy distributions in unpolarized top-quark decay have been extended to next-to-next-to-next-to-leading order (N$^3$LO) in QCD in the massless-bottom approximation~\cite{Chen:2023dkt}. 
(An independent analytic calculation of the leading-colour N$^3$LO contribution to the inclusive width was presented in ref.~\cite{Chen:2023dsi}.) 
Finite-bottom-mass effects on the inclusive width through NNLO were also studied in refs.~\cite{Chen:2023dkt,Chen:2026jwl}. 
However, the inclusive width, conventional $W$-boson helicity fractions, and spin-analyzing power of the $W$-boson momentum direction probe only specific combinations of the full set of helicity structure functions and are not sufficient to determine all the functions that govern the polarized-decay angular distributions.

In this work we fill this gap by calculating the NNLO QCD corrections to all eight helicity structure functions for polarized top-quark decay. 
After introducing the formalism employed to establish the mapping between the (polarization) structure functions and the helicity amplitudes and angular distributions in section~\ref{sec:angularformalism}, we present in detail their respective QCD corrections through NNLO in section~\ref{sec:calculation} with particular attention to polar-angle asymmetries and azimuthal correlations. 
In particular, the NNLO corrections to helicity configurations that vanish in the massless two-body Born decay and are first populated by QCD radiation at NLO are investigated in subsection~\ref{sec:massless}.
We compare independent calculations with $m_b=0$ and finite $m_b$ to quantify bottom-quark-mass effects in subsection~\ref{sec:massive}, and briefly touch on the connection to the angular-distribution analysis in subsection~\ref{sec:phenomenology}.
We conclude in section~\ref{sec:conclusions}.

\section{Helicity density matrix and angular distributions}
\label{sec:angularformalism}
We consider the decay process
\begin{equation}
 t(p_t,s_t)\longrightarrow W^+(q)+X_b,
 \label{eq:process}
\end{equation}
where $p_t^2=m_t^2$, $q^2=m_W^2$, $s_t^2=-1$, and $p_t\cdot s_t=0$. 
The state $X_b$ carries bottom flavour and contains the additional QCD radiation at higher orders. 
With an on-shell $W$ boson, the top decay amplitude in eq.~\eqref{eq:process} can be written as
\begin{equation}
 \mathcal{M}_X=\epsilon_\mu^*(q)M_X^\mu,
 \label{eq:stripped-amplitude}
\end{equation}
where $M_X^\mu$ denotes the reduced vector amplitude with the $W$-boson polarization vector removed. 
After summing over the final-state quantum numbers, we define the hadronic tensor in terms of the reduced amplitudes in eq.~\eqref{eq:stripped-amplitude} as
\begin{equation}
 H^{\mu\nu}=\sum_X M_X^\mu M_X^{\nu *}.
 \label{eq:hadronic-tensor}
\end{equation}
Here, $\sum_X$ denotes the sum over allowed partonic channels and final-state spin and colour quantum numbers, together with the phase-space integration over $X_b$ at fixed $q$. 
The phase-space measure includes the decay-flux factor and the factors of $2\pi$ specified in eq.~(1) of ref.~\cite{Fischer:2001gp}, from which the covariant polarization-state projectors in use are taken. 
(See the text below for more details.)

\subsection{Helicity structure functions and angular distribution}
\label{subsec:angular-distribution}

For the angular distributions in terms of helicity structure functions extracted from the hadronic tensor, we follow closely the conventions used in ref.~\cite{Fischer:2001gp}. 
The spin-independent functions are $H_U$, $H_L$, and $H_F$. The labels $U$ and $L$ denote the summed transverse and longitudinal $W$ contributions, respectively, while $F$ denotes the difference between the positive- and negative-helicity transverse contributions. The corresponding spin-dependent functions are $H_U^P$, $H_L^P$, and $H_F^P$, where the superscript $P$ indicates dependence on the top-quark spin. The remaining functions, $H_I^P$ and $H_A^P$, describe two independent combinations of longitudinal--transverse $W$ interference. We use $H_{UL}$ to denote the sum of the transverse and longitudinal spin-independent contributions, $H_U$ and $H_L$, and $H_{UL}^P$ to denote the corresponding sum of $H_U^P$ and $H_L^P$.
\begin{figure}[H]
 \centering
 \includegraphics[width=0.72\textwidth]{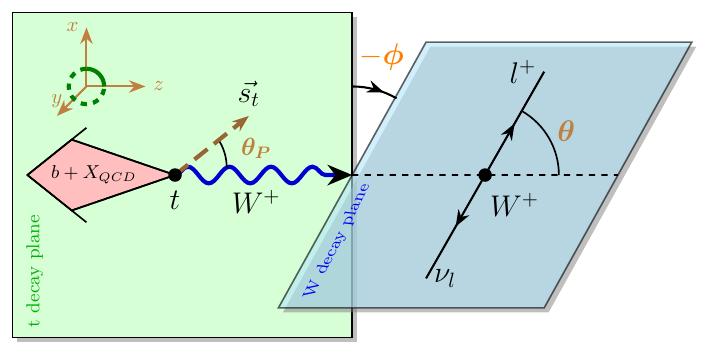}
 \caption{Angular conventions for the cascade decay of a polarized top quark. The angle $\theta_P$ specifies the top-spin direction relative to the $W$ momentum in the top rest frame. The angles $\theta$ and $\phi$ specify the charged-lepton direction in the $W$ rest frame.}
 \label{fig:angles}
\end{figure}

With the angles defined in figure~\ref{fig:angles}, the four-fold distribution can be written as~\cite{Fischer:2001gp}
\begin{align}
 \frac{\mathrm{d}^4\Gamma}{\mathrm{d} E_W\,\mathrm{d}\cos\theta_P\,\mathrm{d}\cos\theta\,\mathrm{d}\phi}
 ={}&\frac{{\cal N}(E_W)}{4\pi}\Bigg\{
 \frac{3}{8}\bigl(H_U+P_t\cos\theta_P H_U^P\bigr)(1+\cos^2\theta) \nonumber\\
 &+\frac{3}{4}\bigl(H_L+P_t\cos\theta_P H_L^P\bigr)\sin^2\theta
 +\frac{3}{4}\bigl(H_F+P_t\cos\theta_P H_F^P\bigr)\cos\theta \nonumber\\
 &+\frac{3}{2\sqrt{2}}P_t\sin\theta_P H_I^P\sin 2\theta\cos\phi
 +\frac{3}{\sqrt{2}}P_t\sin\theta_P H_A^P\sin\theta\cos\phi\Bigg\}.
 \label{eq:fourfold}
\end{align}
Here $P_t$ denotes the degree of top-quark polarization. With the above normalization conventions,
\[
 {\cal N}(E_W)
 =\frac{G_F|V_{tb}|^2m_W^2}{\sqrt{2}\,\pi}
  \sqrt{E_W^2-m_W^2}.
	\]
This factor restores the common electroweak coupling and includes the remaining $W$-boson phase-space factor. The factor $1/(4\pi)$ in eq.~\eqref{eq:fourfold} accounts for the overall angular normalization. The integrated helicity structure functions used below are defined by
\begin{equation}
 \Gamma_i=\int\mathrm{d}E_W\,{\cal N}(E_W)H_i(E_W),
 \label{eq:integrated-structure-functions}
\end{equation}
where the integration is performed over the kinematically allowed $W$-energy range. We use the same labels for $\Gamma_i$ as for $H_i$, including the superscript $P$ for the spin-dependent functions. The branching fraction for $W^+\to\ell^+\nu_\ell$ is factored out throughout, so that $\Gamma_{UL}=\Gamma_U+\Gamma_L$ denotes the partial width for $t\to W^+X_b$. The helicity content of these structure functions can be made explicit through the top--$W$ double density matrix. Following ref.~\cite{Fischer:2001gp}, we define its unnormalized entries by
\begin{equation}
 H^{\lambda_t\lambda_t'}_{\lambda_W\lambda_W'}
 =\sum_X\mathcal{M}_{X,\lambda_t\lambda_W}
 \mathcal{M}_{X,\lambda_t'\lambda_W'}^*.
 \label{eq:double-density-definition}
\end{equation}
Here, $\mathcal{M}_{X,\lambda_t\lambda_W}$ is the reduced amplitude for fixed top-spin and $W$-helicity states. The sum over $X$ has the same meaning as in eq.~\eqref{eq:hadronic-tensor}. With two top-spin states and three $W$-boson helicity states, the top--$W$ double density matrix contains 36 entries before symmetry constraints are imposed. After the inclusive sum over the unobserved system $X_b$, angular-momentum conservation along the $W$-boson momentum direction requires
\[
\lambda_W-\lambda_W'=\lambda_t-\lambda_t',
\]
where $\lambda_t,\lambda_t'=\pm1/2$ and $\lambda_W,\lambda_W'=0,\pm1$~\cite{Fischer:2001gp}. This selection rule allows only ten matrix entries to be nonzero: six diagonal entries and two Hermitian-conjugate pairs of off-diagonal entries. The latter can be represented by $H^{+-}_{+0}$ and $H^{-+}_{-0}$ together with their complex conjugates. Hermiticity therefore leaves six real diagonal entries and two independent complex interference terms, corresponding in general to ten independent real quantities~\cite{Fischer:2018lme}. In the helicity convention used here, we find that the imaginary parts of both interference terms vanish through $\mathcal{O}(\alpha_s^2)$. The double density matrix is therefore real and symmetric through NNLO and is specified by eight independent real quantities, corresponding to the eight helicity structure functions introduced above.

The density-matrix elements are related to the helicity structure functions by
\begin{align}
 H^{++}_{++}&=\frac{H_U+H_F+H_U^P+H_F^P}{4},&
 H^{--}_{00}&=\frac{H_L-H_L^P}{2},\nonumber\\
 H^{+-}_{+0}&=H_I^P+H_A^P,&
 H^{--}_{++}&=\frac{H_U+H_F-H_U^P-H_F^P}{4},\nonumber\\
 H^{++}_{--}&=\frac{H_U-H_F+H_U^P-H_F^P}{4},&
 H^{-+}_{-0}&=H_A^P-H_I^P,\nonumber\\
 H^{++}_{00}&=\frac{H_L+H_L^P}{2},&
 H^{--}_{--}&=\frac{H_U-H_F-H_U^P+H_F^P}{4}.
 \label{eq:density-elements}
\end{align}

\subsection{Helicity fractions and single-angle distributions}
\label{subsec:observables}
We now turn to observables constructed from the integrated structure functions $\Gamma_i$. The $W$-boson helicity fractions characterize the helicity composition of the decay, while the single-angle distributions probe its angular and spin dependence. The $W$-boson helicity fractions are
\begin{equation}
 F_+=\frac{\Gamma_U+\Gamma_F}{2\Gamma_{UL}},\qquad
 F_-=\frac{\Gamma_U-\Gamma_F}{2\Gamma_{UL}},\qquad
 F_0=\frac{\Gamma_L}{\Gamma_{UL}},
 \label{eq:helicity-fractions}
\end{equation}
and satisfy $F_++F_-+F_0=1$. Starting from the energy-integrated angular distribution and integrating over the two complementary angles, we obtain the following normalized single-angle distributions:
\begin{align}
 \frac{1}{\Gamma_{UL}}\frac{\mathrm{d}\Gamma}{\mathrm{d}\cos\theta}
 &=\frac{3}{8}\frac{\Gamma_U+2\Gamma_L}{\Gamma_{UL}}
 \left(1+\alpha_\theta\cos\theta
 +\beta_\theta\cos^2\theta\right),
 \label{eq:costheta-distribution}\\
 \frac{1}{\Gamma_{UL}}\frac{\mathrm{d}\Gamma}{\mathrm{d}\cos\theta_P}
 &=\frac{1}{2}\left(1+P_t\alpha_{\theta_P}\cos\theta_P\right),
 \label{eq:costhetaP-distribution}\\
 \frac{1}{\Gamma_{UL}}\frac{\mathrm{d}\Gamma}{\mathrm{d}\phi}
 &=\frac{1}{2\pi}\left(1+P_t\gamma_\phi\cos\phi\right).
 \label{eq:phi-distribution}
\end{align}
The forward and backward hemispheres are defined by $\cos\theta>0$ and $\cos\theta<0$, respectively, and
\begin{equation}
 A_{\rm FB}\equiv
 \frac{\Gamma(\cos\theta>0)-\Gamma(\cos\theta<0)}{\Gamma_{UL}}.
 \label{eq:afb-definition}
\end{equation}
(See ref.~\cite{Aguilar-Saavedra:2006qvv} for a proposed definition of a generalized angular asymmetry.)
The single-angle coefficients and the forward--backward asymmetry are expressed in terms of the integrated structure functions as
\begin{align}
 \alpha_\theta&=\frac{2\Gamma_F}{\Gamma_U+2\Gamma_L},&
 \beta_\theta&=\frac{\Gamma_U-2\Gamma_L}{\Gamma_U+2\Gamma_L},\nonumber\\
 A_{\rm FB}&=\frac{3\Gamma_F}{4\Gamma_{UL}},&
 \alpha_{\theta_P}&=\frac{\Gamma_{UL}^P}{\Gamma_{UL}},\nonumber\\
 \gamma_\phi&=\frac{3\pi^2}{8\sqrt{2}}\frac{\Gamma_A^P}{\Gamma_{UL}}.
 \label{eq:angular-observables}
\end{align}
The coefficients $\alpha_\theta$ and $\beta_\theta$ determine the charged-lepton polar distribution, while $A_{\rm FB}$ is its forward--backward asymmetry. The coefficient $\alpha_{\theta_P}$ is the spin-analyzing power of the $W$-boson momentum direction in top-quark decay. The $H_I^P$ term in eq.~\eqref{eq:fourfold} is odd in $\cos\theta$ and vanishes upon integration. The azimuthal modulation therefore probes the ratio $\Gamma_A^P/\Gamma_{UL}$. Following ref.~\cite{Czarnecki:2018vwh}, we define the spin-analyzing powers for the individual $W$ helicities as
\begin{equation}
 \alpha_\pm=\frac{\Gamma_U^P\pm\Gamma_F^P}
                  {\Gamma_U\pm\Gamma_F},
 \qquad
 \alpha_0=\frac{\Gamma_L^P}{\Gamma_L},
\end{equation}
such that $\alpha_{\theta_P}=\sum_{\lambda=+, -, 0}
F_\lambda\alpha_\lambda$.

\section{NNLO QCD corrections}
\label{sec:calculation}

We expand every integrated structure function directly in the strong coupling $\alpha_s$ as
\begin{equation}
 \Gamma_i=\Gamma_{\rm prf}\left[c_i^{(0)}+\alpha_s(\mu)c_i^{(1)}
 +\alpha_s^2(\mu)c_i^{(2)}(\mu)+\mathcal{O}(\alpha_s^3)\right],
 \label{eq:perturbative-expansion}
\end{equation}
where the overall prefactor is
\begin{equation}
 \Gamma_{\rm prf}=\frac{G_Fm_W^2m_t}{12\sqrt{2}}|V_{tb}|^2.
 \label{eq:reference-normalization}
\end{equation}
With the quark masses defined in the on-shell scheme, $c_i^{(0)}$, $c_i^{(1)}$, and $\Gamma_{\rm prf}$ are independent of the renormalization scale. 
The explicit scale dependence of the perturbative coefficient $c_i^{(2)}(\mu)$ can be restored by renormalization-group invariance. 
The eight helicity structure functions of the semi-inclusive hadronic tensor at fixed on-shell $W$-boson momentum $q$ are extracted using the covariant projectors and conventions specified in section~\ref{sec:angularformalism}. 
The unobserved partonic states $X_b$ are integrated over inclusively at fixed $q$, retaining the dependence on the $W$-boson energy $E_W$ and the top-quark spin. 
Both ultraviolet and infrared singularities are regulated in $D=4-2\epsilon$ dimensions. 
The QCD coupling $\alpha_s$ is renormalized in the $\overline{\mathrm{MS}}$ scheme, while the top- and bottom-quark masses and the corresponding external-field renormalization constants are defined in the on-shell scheme. 
In the finite-bottom-mass calculation, the required two-mass contributions to the on-shell quark mass and wave-function renormalization constants are taken from ref.~\cite{Fael:2020bgs}, retaining the full dependence on the ratio $m_b/m_t$. 
The conventional naive anticommuting $\gamma_5$ prescription~\cite{Bardeen:1972vi,Chanowitz:1979zu,Gottlieb:1979ix} is sufficient for treating the non-singlet weak current on the open $t$--$b$ fermion line.

As for the computational set-up, we closely follow the workflow employed in the earlier ref.~\cite{Chen:2023dkt} and derive a piecewise series representation for each helicity structure function in question. 
The remaining $W$-energy integration is performed in dimensional regularization, which regulates the infrared-singular contributions near the upper kinematic endpoint. The integration is evaluated at a set of small, nonzero values of $\epsilon$, and the required Laurent coefficients are reconstructed numerically from the integrated results. 
After renormalization and combination of all contributing terms, this procedure yields the integrated functions $\Gamma_i$, without introducing separate local infrared-subtraction counterterms.

For the numerical predictions, we use the top-quark on-shell mass $m_t=172.69$~GeV, $G_F=1.166379\times10^{-5}$~GeV$^{-2}$, $|V_{tb}|=1$, and the renormalization scale $\mu=m_t$. The dimensionless perturbative coefficients $c_i^{(0)}$, $c_i^{(1)}$, and $c_i^{(2)}$ in eq.~\eqref{eq:perturbative-expansion} are evaluated at the fixed rational mass ratio $m_W^2/m_t^2=112/517$. 
The massless-bottom calculation uses $m_b=0$, while the finite-bottom-mass calculation uses $m_b^2/m_t^2=1/1305$, corresponding to a bottom-quark pole mass of $m_b\simeq4.78$~GeV.  
In the overall normalization defined in eq.~\eqref{eq:reference-normalization}, we instead use the nominal dimensional value $m_W=80.377$~GeV together with the above inputs, giving $\Gamma_{\rm prf}\simeq0.766786$~GeV for both bottom-mass treatments. 
For reference, we quote $\alpha_s^{(5)}(m_Z)=0.1179$ at $m_Z=91.1876$~GeV; the central predictions are evaluated directly with the fixed five-flavour $\overline{\mathrm{MS}}$ input $\alpha_s^{(5)}(m_t)=0.1076$, rather than an unrounded value obtained from coupling evolution. 
All observables and finite bottom-quark mass effects\footnote{The massless and finite-bottom-mass calculations are performed separately, with the bottom-quark mass retained in the latter case in both the matrix elements and the phase space.
Closed top-quark-loop contributions are neglected in the massless-bottom calculation as in ref.~\cite{Chen:2023dkt} because of their small numerical impact on the inclusive width, but are retained in the independent finite-bottom-mass calculation.
The differences between the two predictions are referred to below as bottom-quark mass effects.
} are evaluated using unrounded perturbative coefficients; rounding is applied only to the reported values. 
(The displayed digits specify numerical benchmarks at fixed inputs and do not represent the physical accuracy of the NNLO predictions.)

Unless otherwise stated, normalized observables are evaluated as ratios of numerator and denominator truncated at the same perturbative order, without re-expanding the ratio in $\alpha_s$. For $R=N/D$, the NNLO result is
\begin{equation}
 R_{\rm dir}^{\rm NNLO}=
 \frac{N^{(0)}+\alpha_sN^{(1)}+\alpha_s^2N^{(2)}}
 {D^{(0)}+\alpha_sD^{(1)}+\alpha_s^2D^{(2)}}.
 \label{eq:direct-ratio}
\end{equation}

\subsection{Results in the massless-bottom approximation}
\label{sec:massless}

We first present the strict $m_b=0$ result. This limit facilitates direct comparison with existing high-order inclusive calculations and provides a transparent description of the helicity selection rules. We begin with the perturbative coefficients of the integrated structure functions in table~\ref{tab:massless-coefficients}, before examining their combined effect on normalized angular observables.
\begin{table}[!htbp]
 \centering
 \begin{tabular}{lrrr}
  \toprule
  $i$ & $c_i^{(0)}$ & $c_i^{(1)}$ & $c_i^{(2)}$\\
  \midrule
  $UL$     &  $1.938521$ & $-1.545462$ & $-3.457754$\\
  $U$      &  $0.586004$ & $-0.343176$ & $-0.719987$\\
  $L$      &  $1.352517$ & $-1.202285$ & $-2.737768$\\
  $F$      & $-0.586004$ & $0.377038$  & $0.781606$\\
  $UL^P$   &  $0.766514$ & $-0.837909$ & $-1.965453$\\
  $U^P$    & $-0.586004$ & $0.377988$  & $0.786359$\\
  $L^P$    &  $1.352517$ & $-1.215897$ & $-2.751812$\\
  $F^P$    &  $0.586004$ & $-0.350842$ & $-0.729320$\\
  $I^P$    & $-0.445135$ & $0.337224$  & $0.745964$\\
  $A^P$    &  $0.445135$ & $-0.341334$ & $-0.747236$\\
  \bottomrule
 \end{tabular}
\caption{Perturbative coefficients of the energy-integrated helicity structure functions for $m_b=0$, defined by $\Gamma_i/\Gamma_{\rm prf}=c_i^{(0)}+\alpha_s c_i^{(1)} +\alpha_s^2 c_i^{(2)}+\mathcal{O}(\alpha_s^3)$. The combinations $\Gamma_{UL}=\Gamma_U+\Gamma_L$ and $\Gamma_{UL}^P=\Gamma_U^P+\Gamma_L^P$ are listed alongside the eight independent functions.}
 \label{tab:massless-coefficients}
\end{table}
\FloatBarrier
The coefficients in table~\ref{tab:massless-coefficients} separate the successive perturbative orders; their numerical impact also depends on the corresponding powers of $\alpha_s$. To quantify the additional correction to each integrated function at NNLO, we define
\begin{equation}
\delta_i^{\rm NNLO}
=\frac{\Gamma_i^{\rm NNLO}-\Gamma_i^{\rm NLO}}{\Gamma_i^{\rm NLO}}
=\frac{\alpha_s^2c_i^{(2)}}{c_i^{(0)}+\alpha_sc_i^{(1)}},
\label{eq:relative-nnlo-shift}
\end{equation}
where $\Gamma_i^{\rm NLO}$ and $\Gamma_i^{\rm NNLO}$ denote cumulative predictions evaluated with the same input parameters. For the massless benchmark, the NNLO terms reduce the magnitudes of the eight independent structure functions by approximately $1.5\%$--$2.6\%$ relative to NLO. For example, $\Gamma_U$ and $\Gamma_L$ decrease by about $1.5\%$ and $2.6\%$, respectively, while $\Gamma_{UL}$ decreases by about $2.3\%$. These differences show that the NNLO corrections \textit{cannot} be represented by a common multiplicative factor and change the relative weights of the angular contributions. 
For $m_b=0$, the LO width and the successive QCD corrections give $\Gamma_{UL}^{\rm NNLO}=(1.4864-0.1275-0.0307)~\mathrm{GeV} =1.3282~\mathrm{GeV}$. Its renormalization-scale dependence is discussed in subsection~\ref{sec:phenomenology}.

Having established the corrections to the individual structure functions and the total width, we now turn to the normalized observables in table~\ref{tab:massless-angular}. In the massless theory the right-handed fraction vanishes at Born level, $F_+^{\rm LO}=0$. It is generated by QCD radiation and is therefore much smaller than $F_-$ and $F_0$~\cite{Fischer:2000kx}. We quote its cumulative NLO and NNLO predictions as absolute fractions. A relative correction normalized to the vanishing Born result is undefined, whereas a comparison of the NNLO prediction with the nonzero NLO result is well defined. The left-handed and longitudinal fractions are nonzero at Born level and receive moderate shifts because the numerator and total-rate corrections partially cancel in the ratios.

The lower block presents the quantities defined in eq.~\eqref{eq:angular-observables}, which describe the charged-lepton polar distribution and its forward--backward asymmetry, together with the top-spin and azimuthal modulations. Their radiative shifts depend on the relative corrections to the corresponding numerator and denominator. 

\begin{table}[!htbp]
 \centering
 \begin{tabular}{lrrr}
  \toprule
  Observable & LO & NLO & NNLO\\
  \midrule
  $F_+$ & $0$ & $0.001028$ & $0.001258$\\
  $F_-$ & $0.302294$ & $0.308795$ & $0.310914$\\
  $F_0$ & $0.697706$ & $0.690177$ & $0.687829$\\
  \midrule
  $\alpha_\theta$ & $-0.356121$ & $-0.364184$ & $-0.366928$\\
  $\beta_\theta$ & $-0.643879$ & $-0.633384$ & $-0.630091$\\
  $A_{\rm FB}$ & $-0.226721$ & $-0.230826$ & $-0.232242$\\
  $\alpha_{\theta_P}$ & $0.395412$ & $0.381641$ & $0.377324$\\
  $\gamma_\phi$ & $0.600948$ & $0.603100$ & $0.603968$\\
  \bottomrule
 \end{tabular}
\caption{LO, NLO, and NNLO predictions for the $W$-boson helicity fractions and single-angle observables defined in eqs.~\eqref{eq:helicity-fractions} and~\eqref{eq:angular-observables}, for $m_b=0$. Each prediction is obtained from the ratio of numerator and denominator evaluated cumulatively through the indicated order, without re-expanding the ratio in $\alpha_s$.}
\label{tab:massless-angular}
\end{table}
Table~\ref{tab:massless-angular} shows that the NNLO corrections modify the polar-angle and azimuthal correlations differently. The spin-analyzing power of the $W$-boson momentum direction, $\alpha_{\theta_P}$, decreases by about $1.1\%$ relative to NLO, whereas the azimuthal-modulation coefficient $\gamma_\phi$ increases by about $0.14\%$. These opposite shifts follow from the relative corrections to their numerators and the total width: $\Gamma_{UL}^P$ receives a larger fractional reduction than $\Gamma_{UL}$, while $\Gamma_A^P$ receives a slightly smaller one. Consequently, normalization to the total width does not remove the NNLO corrections to the angular shape.

For $m_b=0$ and an on-shell $W$ boson, our total width agrees numerically with the NNLO result provided in the supplementary material of ref.~\cite{Chen:2023dkt}, after matching the input parameters and the included contributions. 
We also compare the unpolarized and polarized inclusive rates, $\Gamma_{UL}$ and $\Gamma_{UL}^P$, with those of ref.~\cite{Czarnecki:2018vwh}. 
For both rates, the differences between the NNLO coefficients are smaller than the changes obtained by extending the reference expansion in $x=m_W/m_t$ from $x^8$ to $x^{10}$. 
(Closed top-quark-loop contributions are removed from the reference predictions to match their omission in our massless-bottom calculation.)

We next examine the dependence on the ratio prescription. 
For the five single-angle observables in table~\ref{tab:massless-angular}, the strict NNLO expansion gives
\begin{equation}
 \begin{aligned}
  \alpha_\theta&=-0.366381,\\
  \beta_\theta&=-0.630772,\\
  A_{\rm FB}&=-0.231976,\\
  \alpha_{\theta_P}&=0.378169,\\
  \gamma_\phi&=0.603815.
 \end{aligned}
\end{equation}
Although the numerator and denominator in eq.~\eqref{eq:direct-ratio} are truncated at NNLO, leaving the denominator unexpanded generates partial higher-order terms when the ratio itself is expanded. The direct and strict prescriptions have identical perturbative coefficients through NNLO and first differ at $\mathcal{O}(\alpha_s^3)$.

The normalized observables discussed above combine several top--$W$ helicity configurations. To resolve the origin of the suppressed contributions, we now examine the individual double density-matrix elements that vanish at Born level in the massless-bottom approximation.
At Born level, the massless structure functions satisfy
\begin{equation}
 H_U=-H_U^P=-H_F=H_F^P,\qquad H_L=H_L^P,
 \qquad H_I^P=-H_A^P,
 \label{eq:massless-born-relations}
\end{equation}
in the sign convention of eq.~\eqref{eq:fourfold}. 
The Born-level zeros in the double density matrix have two distinct origins. In two-body decay kinematics, we have $\lambda_t=\lambda_W-\lambda_b$ with the top-spin projection defined along the $W$ momentum. 
The configurations associated with $H^{++}_{++}$ and $H^{--}_{00}$ require $\lambda_b=+1/2$ and are therefore absent for a massless bottom quark produced by the left-chiral weak current. Their interference $H^{+-}_{+0}$ also vanishes. A finite bottom mass permits this opposite-helicity component and makes these three entries nonzero already at Born level. In contrast, $H^{--}_{++}$ and $H^{++}_{--}$ would require $\lambda_b=\pm3/2$. They are forbidden by two-body angular-momentum conservation irrespective of $m_b$, and neither a finite bottom mass nor virtual corrections to the two-body final state can lift these zeros~\cite{Fischer:2001gp}. Real radiation allows the multiparton system $X_b$ to carry additional angular momentum, populating all five entries even for $m_b=0$. Since these entries vanish at Born level and first appear at $\mathcal{O}(\alpha_s)$, the $\mathcal{O}(\alpha_s^2)$ terms provide the first correction to their leading nonzero contributions.

For the integrated matrix elements, we use $\Gamma$ with the same helicity indices and energy-integration convention as for $\Gamma_i$. Table~\ref{tab:massless-born-forbidden} gives the normalized results at NLO and NNLO.
\begin{table}[!htbp]
 \centering
 \begin{tabular}{lrr}
  \toprule
  Normalized matrix element & NLO & NNLO\\
  \midrule
  $\Gamma^{++}_{++}/\Gamma_{UL}$ & $9.260\times10^{-4}$ & $1.146\times10^{-3}$\\
  $\Gamma^{--}_{00}/\Gamma_{UL}$ & $4.132\times10^{-4}$ & $4.697\times10^{-4}$\\
  $\Gamma^{+-}_{+0}/\Gamma_{UL}$ & $-2.495\times10^{-4}$ & $-2.638\times10^{-4}$\\
  \midrule
  $\Gamma^{--}_{++}/\Gamma_{UL}$ & $1.020\times10^{-4}$ & $1.120\times10^{-4}$\\
  $\Gamma^{++}_{--}/\Gamma_{UL}$ & $1.308\times10^{-4}$ & $1.573\times10^{-4}$\\
  \bottomrule
 \end{tabular}
\caption{Integrated double density-matrix elements that vanish at Born level for $m_b=0$, normalized to the total width $\Gamma_{UL}$. The NLO column gives their leading nonzero predictions, while the NNLO column includes the $\mathcal{O}(\alpha_s^2)$ corrections. In each column, the numerator and denominator are evaluated cumulatively through the same order, and their ratio is not re-expanded.}
 \label{tab:massless-born-forbidden}
\end{table}
\FloatBarrier
Compared with the dominant helicity fractions, these radiation-induced entries exhibit larger relative shifts. The normalized diagonal entries increase by $9.8\%$--$23.7\%$ from NLO to NNLO, while the magnitude of the interference term increases by $5.7\%$. These changes include the correction to the total-width denominator. Despite the larger relative corrections, the normalized magnitudes remain at the $10^{-4}$--$10^{-3}$ level.

\subsection{Finite bottom-quark mass effects}
\label{sec:massive}
Table~\ref{tab:massive-coefficients} gives the coefficients for $m_b^2/m_t^2=1/1305$ in the same order and normalization as table~\ref{tab:massless-coefficients}.
\begin{table}[!htbp]
 \centering
 \begin{tabular}{lrrr}
  \toprule
  $i$ & $c_i^{(0)}$ & $c_i^{(1)}$ & $c_i^{(2)}$\\
  \midrule
  $UL$     &  $1.933220$ & $-1.522758$ & $-3.441345$\\
  $U$      &  $0.585685$ & $-0.342110$ & $-0.723233$\\
  $L$      &  $1.347535$ & $-1.180648$ & $-2.718112$\\
  $F$      & $-0.584224$ &  $0.369370$ &  $0.772400$\\
  $UL^P$   &  $0.763152$ & $-0.822738$ & $-1.955229$\\
  $U^P$    & $-0.584224$ &  $0.370299$ &  $0.777225$\\
  $L^P$    &  $1.347376$ & $-1.193038$ & $-2.732454$\\
  $F^P$    &  $0.585685$ & $-0.349736$ & $-0.732756$\\
  $I^P$    & $-0.443783$ &  $0.331308$ &  $0.740817$\\
  $A^P$    &  $0.444024$ & $-0.336642$ & $-0.743819$\\
  \bottomrule
 \end{tabular}
\caption{Perturbative coefficients of the energy-integrated helicity structure functions for $m_b^2/m_t^2=1/1305$, defined by $\Gamma_i/\Gamma_{\rm prf}=c_i^{(0)}+\alpha_s c_i^{(1)} +\alpha_s^2 c_i^{(2)}+\mathcal{O}(\alpha_s^3)$. The normalization $\Gamma_{\rm prf}$ is the same as in the massless-bottom calculation.}
\label{tab:massive-coefficients}
\end{table}
\FloatBarrier
At NLO, all eight integrated structure functions agree with the results of ref.~\cite{Fischer:2001gp} for both bottom-mass treatments. At NNLO, omitting closed top-quark loops in both calculations, we reproduce the relative mass correction of $-1.47\%$ to $c_{UL}^{(2)}$ reported in refs.~\cite{Chen:2023dkt,Chen:2026jwl} when the bottom quark is treated as massless in closed loops and in the corresponding direct real-emission contributions. Retaining the bottom-quark mass in these contributions reduces the magnitude of this correction to $0.64\%$ at $\mu=m_t$.

The NNLO total width for finite $m_b$ is $1.3262$~GeV, which is $0.154\%$ smaller than the massless-bottom prediction. The bottom-quark mass plays a qualitatively different role in helicity-suppressed channels. In particular, the right-handed $W$ fraction is already nonzero at Born level,
\begin{equation}
 F_+^{\rm LO}(m_b)=3.78\times10^{-4}.
 \label{eq:massive-born-fplus}
\end{equation}

For a normalized observable $X$, we define the finite-mass shift through order $n$ as
\begin{equation}
 \Delta_{m_b}X^{[n]}=X^{[n]}(m_b)-X^{[n]}(0).
 \label{eq:mass-shifts}
\end{equation}
Table~\ref{tab:massive-observables} shows the LO, NLO, and NNLO predictions at finite $m_b$. The last column gives the signed mass shifts defined in eq.~\eqref{eq:mass-shifts}.

\begin{table}[!htbp]
 \centering
 \begin{tabular}{lrrrr}
  \toprule
  Observable & LO & NLO & NNLO & $\Delta_{m_b}X^{\rm NNLO}$\\
  \midrule
  $F_+$ & $0.000378$ & $0.001242$ & $0.001435$ & $1.77\times10^{-4}$\\
  $F_-$ & $0.302580$ & $0.308967$ & $0.311078$ & $1.65\times10^{-4}$\\
  $F_0$ & $0.697042$ & $0.689791$ & $0.687486$ & $-3.42\times10^{-4}$\\
  \midrule
  $\alpha_\theta$ & $-0.356152$ & $-0.364216$ & $-0.366988$ & $-5.93\times10^{-5}$\\
  $\beta_\theta$ & $-0.642957$ & $-0.632844$ & $-0.629611$ & $4.81\times10^{-4}$\\
  $A_{\rm FB}$ & $-0.226652$ & $-0.230794$ & $-0.232233$ & $9.55\times10^{-6}$\\
  $\alpha_{\theta_P}$ & $0.394757$ & $0.381280$ & $0.376975$ & $-3.49\times10^{-4}$\\
  $\gamma_\phi$ & $0.601092$ & $0.603178$ & $0.604042$ & $7.39\times10^{-5}$\\
  \bottomrule
 \end{tabular}
\caption{LO, NLO, and NNLO predictions for the $W$-boson helicity fractions and single-angle observables for $m_b^2/m_t^2=1/1305$, using the cumulative-ratio prescription of table~\ref{tab:massless-angular}. 
The last column gives $\Delta_{m_b}X^{\rm NNLO}=X^{\rm NNLO}(m_b)-X^{\rm NNLO}(0)$, with both predictions evaluated at the same $\alpha_s$ and other common inputs. These differences are calculated before rounding.}
 \label{tab:massive-observables}
\end{table}
\FloatBarrier

The NNLO mass shifts in the last column remain below $5\times10^{-4}$ in magnitude, with the largest shifts occurring in $\beta_\theta$, $\alpha_{\theta_P}$, and $F_0$. A small absolute shift can nevertheless be relatively important for $F_+$ because its massless value is suppressed. At NNLO, the relative mass correction to $F_+$ is $14.1\%$, while the relative shifts of the other seven observables average about $0.04\%$ in magnitude. The absolute mass shift in $F_+$ decreases from $3.78\times10^{-4}$ at LO to $2.14\times10^{-4}$ at NLO and $1.77\times10^{-4}$ at NNLO. For comparison, the ATLAS--CMS combination at $\sqrt{s}=8$~TeV quotes an absolute uncertainty of $0.007$ on $F_+$~\cite{CMS:2020ezf}, about 40 times the shift between our two NNLO predictions.

We also examine the spin-analyzing powers for the individual $W$ helicities. Using the rates through NNLO, we obtain $\alpha_-=-0.9990$ and $\alpha_0=0.9986$ for both bottom-mass treatments to the precision shown. In contrast, $\alpha_+$ increases from $0.8220$ for $m_b=0$ to $0.8439$ for finite $m_b$. Its contribution to the inclusive spin-analyzing power is nevertheless suppressed by the smallness of $F_+$. For both $m_b=0$ and $m_b\neq 0$, all three spin-analyzing powers satisfy $|\alpha_\lambda|<1$ at NNLO, confirming the expectation expressed in ref.~\cite{Czarnecki:2018vwh}.

\subsection{Perturbative uncertainties and phenomenological implications}
\label{sec:phenomenology}

We assess the QCD renormalization-scale dependence over the conventionally chosen interval $m_t/2\leq\mu\leq2m_t$, keeping the masses and other input parameters fixed and including the explicit scale dependence of $c_i^{(2)}(\mu)$. 
We obtain $\alpha_s^{(5)}(\mu)$ by four-loop evolution~\cite{vanRitbergen:1997va} from the central value $\alpha_s^{(5)}(m_t)=0.1076$. For normalized observables, we use the prescription in eq.~\eqref{eq:direct-ratio}, varying the renormalization scale simultaneously in the numerator and denominator while keeping both at the same perturbative order. Their separate scale uncertainties are not combined as independent errors. When assessing the decay-level angular distribution, we hold the production polarization $P_t$ fixed and treat uncertainties associated with top-quark production separately. The relative NNLO scale variations of the total width are ${}^{+0.49\%}_{-0.46\%}$ for $m_b=0$ and ${}^{+0.48\%}_{-0.46\%}$ for finite $m_b$. For the massless NNLO structure functions, the relative changes at $(m_t/2,2m_t)$ are $(-0.302,+0.329)\%$ for $U$, $(-0.527,+0.559)\%$ for $L$, $(-0.331,+0.362)\%$ for $F$, $(-0.333,+0.364)\%$ for $U^P$, $(-0.530,+0.563)\%$ for $L^P$, $(-0.307,+0.335)\%$ for $F^P$, $(-0.426,+0.456)\%$ for $I^P$, and $(-0.427,+0.458)\%$ for $A^P$.
We note that the conventional QCD renormalization-scale variation is a diagnostic of residual perturbative dependence rather than a true or faithful estimate of missing higher-order corrections. 
For the benchmark inputs of ref.~\cite{Chen:2023dkt}, the massless N$^3$LO correction at $\mu=m_t$ lowers the total width by about $0.8\%$ relative to NNLO, exceeding the conventional NNLO scale uncertainty. This example illustrates the limitations of renormalization-scale variation but does not determine the missing higher-order corrections to the individual polarized structure functions.

ATLAS measured the triple-differential angular decay rate in $t$-channel single-top production at $\sqrt{s}=8$~TeV~\cite{ATLAS:2017rcx}. A later $13$~TeV analysis extracted the three components of the top-quark polarization from charged-lepton angular distributions~\cite{ATLAS:2022polarization}. In the triple-differential analysis, the spectator jet direction defines the spin axis. The ATLAS polar angles $\theta$ and $\theta^*$ correspond to our $\theta_P$ and $\theta$, respectively. 
Our positive $x$-axis points along the projection of the spin axis onto the plane perpendicular to the $W$ momentum. The ATLAS $x$-axis points in the opposite direction, giving $\phi^*_{\rm ATLAS}=\phi+\pi\pmod{2\pi}$. Following refs.~\cite{Boudreau:2013yna,ATLAS:2017rcx}, we expand the normalized angular distribution in a finite basis of products of spherical harmonics,
\begin{equation}
 \frac{1}{\Gamma_{UL}}
 \frac{\mathrm{d}^3\Gamma}
 {\mathrm{d}\cos\theta_P\,\mathrm{d}\cos\theta\,\mathrm{d}\phi}
 =
 \sum_{k=0}^{1}\sum_{l=0}^{2}\sum_{m=-k}^{k}
 a_{k,l,m}M_{k,l}^{m}(\theta_P,\theta,\phi).
 \label{eq:experimental-angular-expansion}
\end{equation}
Only terms satisfying $|m|\leq\min(k,l)$ are included in the sum. The basis functions are defined by
\begin{equation}
 M_{k,l}^{m}(\theta_P,\theta,\phi)
 =
 \sqrt{2\pi}\,
 Y_k^m(\theta_P,0)Y_l^m(\theta,\phi).
 \label{eq:experimental-angular-basis}
\end{equation}
In the ATLAS convention, our predicted coefficients are therefore $a^{\rm ATLAS}_{k,l,m}=(-1)^m a_{k,l,m}$. The angular coefficients are estimated from moments of the measured distribution. In the ATLAS analysis, background contributions are subtracted from these moments, and detector acceptance and angular resolution are corrected with a migration matrix obtained from simulated events. The deconvolved coefficients and their covariance matrix can then be compared with decay-level predictions. The expansion above and the energy-integrated form of eq.~\eqref{eq:fourfold} describe the same angular distribution. The integrated structure functions calculated here determine the coefficients $a_{k,l,m}$ through NNLO via the relations given in appendix~\ref{app:angular-coefficients}.

Our results provide the NNLO decay-level SM input for these angular analyses, both in the massless-bottom approximation and with finite $m_b$. A direct comparison with data additionally requires a consistent treatment of top-quark production, event selection, and detector corrections, which are beyond the scope of the present work.  
The angular coefficients or moments of the angular distributions are the natural quantities to which the inclusive NNLO structure functions can be matched.

\section{Conclusions}
\label{sec:conclusions}
We have calculated the NNLO QCD corrections to the eight helicity structure functions governing all angular distributions in polarized top-quark decay, retaining the bottom-quark mass effects consistently to $\mathcal{O}(\alpha_s^2)$. 
At NLO, all structure functions agree with the known analytic results.

With the present setting of input parameters, the inclusive top decay widths at NNLO in QCD are $1.3282$~GeV for $m_b=0$ and $1.3262$~GeV for finite $m_b$. 
The corresponding QCD renormalization-scale variations over $m_t/2\leq\mu\leq2m_t$ are ${}^{+0.49\%}_{-0.46\%}$ and ${}^{+0.48\%}_{-0.46\%}$, respectively. For the individual massless-bottom structure functions, the NNLO terms change the cumulative NLO results by approximately $1.5\%$--$2.6\%$. The different corrections to the individual functions show that the NNLO effects cannot be represented by a common correction factor: they modify the relative weights of the polar and azimuthal contributions to the normalized decay distribution.

Several helicity configurations vanish in the massless two-body Born decay and are first generated by real QCD radiation at $\mathcal{O}(\alpha_s)$. For these channels, the $\mathcal{O}(\alpha_s^2)$ terms constitute the first perturbative correction beyond their leading nonzero contributions.
Finite-bottom-mass effects are small for the inclusive width and for the dominant helicity channels, but they are relatively more important for helicity-suppressed contributions. 
At NNLO, the finite-mass shifts of all eight observables in table~\ref{tab:massive-observables} are below $5\times10^{-4}$ in magnitude. The right-handed fraction $F_+$ increases from $1.258\times10^{-3}$ to $1.435\times10^{-3}$, a $14.1\%$ increase over its massless-bottom value. The relative shifts of the other seven observables average about $0.04\%$ in magnitude.
The finite-mass calculation therefore provides a controlled description of the helicity-flip channels without significantly altering the dominant angular contributions. 
Our results provide NNLO decay-level SM inputs for polarized-top angular analyses. 
They can be combined with polarized single-top and top-quark pair production calculations through the corresponding spin density matrices and can be mapped onto the angular moments used in experimental analyses.

\acknowledgments

We thank Xin Guan, Xiang Chen, Zhe Li and HongYang Han for helpful communications, and Han Zhang for feedback on the manuscript.
This work was supported by the Natural Science Foundation of China under contract Nos.~12675122, 12235008, and 12321005, and by grants from the Department of Science and Technology of Shandong Province (Nos.~tsqn202312052 and 2024HWYQ-005).

Generative AI agents were used, under the supervision of the authors, for the automation of the initial human-developed implementations of the computations in this work (based on the workflow described in ref.~\cite{Chen:2023dkt}) and for polishing the manuscript.

\appendix
\section{Angular coefficients in terms of integrated structure functions}
\label{app:angular-coefficients}

We use the spherical-harmonic basis of eq.~\eqref{eq:experimental-angular-basis} with the standard Condon--Shortley convention. Projection with $M_{k,l}^{m*}$ gives the angular coefficients in terms of the integrated functions defined in eqs.~\eqref{eq:fourfold} and~\eqref{eq:integrated-structure-functions}:
\begin{align}
 a_{0,0,0}&=\frac{1}{\sqrt{8\pi}},&
 a_{0,1,0}&=\frac{\sqrt{3}}{4\sqrt{2\pi}}\frac{\Gamma_F}{\Gamma_{UL}},\nonumber\\
 a_{0,2,0}&=\frac{1}{4\sqrt{10\pi}}\frac{\Gamma_U-2\Gamma_L}{\Gamma_{UL}},&
 a_{1,0,0}&=\frac{P_t}{2\sqrt{6\pi}}\frac{\Gamma_U^P+\Gamma_L^P}{\Gamma_{UL}},\nonumber\\
 a_{1,1,0}&=\frac{P_t}{4\sqrt{2\pi}}\frac{\Gamma_F^P}{\Gamma_{UL}},&
 a_{1,2,0}&=\frac{P_t}{4\sqrt{30\pi}}\frac{\Gamma_U^P-2\Gamma_L^P}{\Gamma_{UL}}.
 \label{eq:angular-coefficients-diagonal}
\end{align}
The real parts of the two independent interference coefficients are
\begin{equation}
 \operatorname{Re}a_{1,1,1}=\frac{P_t}{2\sqrt{\pi}}\frac{\Gamma_A^P}{\Gamma_{UL}},
 \qquad
 \operatorname{Re}a_{1,2,1}=\frac{P_t}{2\sqrt{5\pi}}\frac{\Gamma_I^P}{\Gamma_{UL}}.
 \label{eq:angular-coefficients-interference}
\end{equation}
Reality implies $a_{k,l,-m}=a_{k,l,m}^*$. Our calculation gives
\begin{equation}
 \operatorname{Im}a_{1,1,1}=\operatorname{Im}a_{1,2,1}=0
 \qquad\text{through }\mathcal{O}(\alpha_s^2).
\end{equation}
These expressions apply to both bottom-mass treatments. 

The conversion retains all six diagonal density-matrix entries. In particular,
\begin{equation}
 \Gamma_F^P=\Gamma_U-2\bigl(\Gamma^{--}_{++}+\Gamma^{++}_{--}\bigr).
\end{equation}
Thus $a_{1,1,0}$ involves $\Gamma_F^P$, not $\Gamma_U$ in general. Their equality in the two-body limit cannot be imposed once real radiation populates the two additional transverse entries.

\bibliographystyle{JHEP}
\bibliography{reference}

\end{document}